\documentclass[10pt,journal]{IEEEtran}
\usepackage{amsmath,amssymb,booktabs,graphicx,cite}
\usepackage[hidelinks,pdfauthor={Chia-Ho Ou},pdftitle={Eigenstate-Aligned Constraint-Typed Quantum Mixers for Hardware-Aware Constrained Optimization}]{hyperref}
\newcommand{\ii}{\mathrm{i}}
\newcommand{\EE}{\mathbb{E}}
\newcommand{\Rea}{\operatorname{Re}}
\newcommand{\CZ}{\mathrm{CZ}}
\newcommand{\one}{\mathbf{1}}
\newcommand{\tr}{\operatorname{tr}}
\newcommand{\ket}[1]{|#1\rangle}
\newtheorem{theorem}{Theorem}
\newtheorem{corollary}{Corollary}
\begin{document}
\title{Eigenstate-Aligned Constraint-Typed\\Quantum Mixers for Hardware-Aware\\Constrained Optimization}
\author{Chia-Ho~Ou\thanks{Chia-Ho Ou is with the Graduate School of Information Sciences, Tohoku University, Sendai, Japan, and the Department of Computer Science and Information Engineering, National Pingtung University, Pingtung, Taiwan (e-mail: cho@mail.nptu.edu.tw).}}
\markboth{Preprint}{Ou: Eigenstate-Aligned Constraint-Typed Quantum Mixers}
\maketitle
\begin{abstract}
A two-qubit mixer can preserve the span of three allowed labels yet disturb the prepared state when the cost phase is zero. Eigenstate-aligned constraint-typed (EACT) compilation selects transitions from local feasibility tables and adjusts the relative phases of active and idle labels. For fixed rotation axes, an exact expression relates control-phase errors to echo return. When the phase of the fourth label is free, the pattern of nonzero entries in the three-label unitary determines whether zero, one or two controlled-Z gates are necessary. The classification also identifies all phases that attain the minimum. The ordered EACT mixer requires exactly two such gates whenever both transitions transfer amplitude. For uniform preparation, one gate per transition suffices because the two sign changes on the unused label cancel. On three superconducting processors, mean echo return over six nonzero angles was 0.933 for EACT and 0.264 for a control with different axes and phases. Across 36 configurations of 156-variable problems, joint synthesis used 2,060 controlled-Z gates compared with 2,504 for conventional separate rotations. In 27 configurations, the best feasible sample from the jointly synthesized circuit violated a restriction imposed by compilation. At matched entangling gate count and depth, the mean best normalized gap in 4,096 shots was 0.383 for this circuit and 0.444 for its zero-cost-angle control. Enforcing the compiled restrictions changed the mean gap difference from $-0.061$ to $-0.039$. The 95\% paired interval for the change was $[-0.024,0.068]$.
\end{abstract}

\section{Introduction}
\IEEEPARstart{C}{onsider} two binary decisions that cannot both take the value one. A circuit can move population between $00$ and $01$ when the first bit is zero, then between $00$ and $10$ when the second bit is zero. Neither operation populates $11$. Yet the first rotation can shift the phase of $00$ and $01$ relative to $10$. The second rotation then converts that relative phase into a change in population. Even with a constant objective, the mixer can favor one allowed decision over another.

This example separates two design requirements in constrained quantum optimization. The intended local support must remain invariant. If the prepared state represents the reference distribution, a further requirement is that the mixer return this state up to phase whenever the cost layer acts trivially. The second requirement can be tested by reversing state preparation. A forward measurement of forbidden labels alone cannot detect its failure.

The quantum approximate optimization algorithm alternates cost and mixing operations \cite{farhi}. The quantum alternating operator ansatz permits products of partial mixers \cite{hadfield}. $XY$ exchange interactions conserve excitation number \cite{wang}, and more general constructions use transition graphs or a stabilizer description \cite{fuchs,lx}. The choice of a mixer eigenstate for initialization has been studied for constrained problems \cite{he} and for warm starts \cite{egger,tate}. Grover mixers phase a prepared vector globally \cite{grover} or on disjoint subsystems \cite{choi}.

For three colors on two qubits, Fuchs \emph{et al.} \cite{maxk} prepare a uniform superposition of three labels and apply two successive controlled rotations. Staggered quantum walks combine exponentials of reflections on graph partitions \cite{portugal}. Independent-set Hamiltonians assign amplitudes to allowed flips \cite{wild}, and the Flip-or-Stay construction fixes a blocked label \cite{flip}. Warm-started exchange mixers use normalized weights and phases on idle labels to preserve an eigenstate in each sublayer \cite{bucher}. These constructions overlap on a three-vertex path. Section~\ref{sec:connection} identifies the precise correspondence on the allowed labels.

Two implementation questions arise on binary hardware. First, the construction of Shende and Markov \cite[Prop.~10]{incomplete} implies an upper bound of two controlled-Z (CZ) gates when the fourth phase is free. Which three-label actions require both gates, and which phases attain the minimum? Second, compilation can fix bits that the original problem allows to change. How often does the best feasible measurement then lie outside the ideal circuit domain?

A local feasibility table specifies the allowed transitions on each hardware edge selected for eigenstate-aligned constraint-typed (EACT) mixing. An echo formula quantifies control-phase errors for fixed rotation axes. Theorem~\ref{th:cz} gives matching lower bounds and all minimizing phases for an arbitrary three-label unitary. For two active uniform stages, one CZ per stage attains the minimum. On a specified ring with uniform initialization and a common cost angle, one EACT layer attains a lower mean cost than any product of uniform-axis Grover mixers with independent site phases and no additional local rotations (Theorem~\ref{th:ring}).

Four experiments on three processors test alignment, compare implementations, vary depth and change pairings between rounds. Scoring the same measurements with and without the compiled restrictions distinguishes feasibility for the original problem from membership in the ideal circuit domain.

\section{Constraint Types and Aligned Transitions}
\subsection{From a Feasible Assignment to a Local Register}
Let $\Omega\subseteq\{0,1\}^n$ contain the assignments satisfying all constraints, and let $E$ be the objective to minimize. The available constraints may include linear inequalities, integer equalities and binary parity equations. Elimination over $\mathbb F_2$ expresses the coordinates on a pivot set $P$ in terms of the free coordinates $F$,
\begin{equation}
 x=L(u),\qquad x_F=u,\quad x_P=c\oplus Gu .
 \label{eq:lift}
\end{equation}
Integer equalities can contribute necessary parity rows. The final feasibility test retains the original equalities. A feasible anchor $\bar u$ satisfies $L(\bar u)\in\Omega$.

For a candidate hardware edge $(a,b)$ between free coordinates, define the four entries
\begin{equation}
 \sigma_{ab}(r)=\one\{L(\bar u_{ab\leftarrow r})\in\Omega\},
 \quad r\in(00,01,10,11).
 \label{eq:signature}
\end{equation}
The subscript denotes replacement of the two anchor bits. All other free coordinates remain fixed, and the pivot coordinates are recomputed. Thus the table accounts for indirect effects of a flip through parity constraints. Table~\ref{tab:types} lists the six patterns for which the compiler assigns a two-qubit mixer. The same pattern may arise from several constraints.

\begin{table}[t]
\caption{Local types in the order $00,01,10,11$. The permutation $Q$ maps the canonical labels to the indicated set.}
\label{tab:types}
\centering\small
\begin{tabular}{@{}cllc@{}}
\toprule
Pattern & Allowed labels & Canonical operation & $Q$\\
\midrule
0110 & $01,10$ & Exchange & $I$\\
1001 & $00,11$ & Exchange & $X_b$\\
1110 & $00,01,10$ & Two transitions & $I$\\
0111 & $01,10,11$ & Two transitions & $X_aX_b$\\
1101 & $00,01,11$ & Two transitions & $X_b$\\
1011 & $00,10,11$ & Two transitions & $X_a$\\
\bottomrule
\end{tabular}
\end{table}

A set of disjoint pairs defines a tensor product of local registers. A permutation $Q$ acts after the canonical preparation and conjugates the canonical mixer. Each ideal block retains its labels at the boundaries of the logical mixing and diagonal cost operations. Intermediate native gates may temporarily populate other labels. Joint feasibility requires an additional condition. For example, if at most one of four bits can be one, both pairs at anchor $0000$ admit $00,01,10$. Their product admits $0101$, which violates the original constraint. Section~\ref{sec:compile} describes the resulting restriction and the final feasibility check.

\subsection{Two Allowed Labels}
Write $R_k(t)=\exp(-\ii t\sigma_k/2)$ for Pauli axis $k$. On the single-excitation register, the exchange operation is
\begin{equation}
 U_{\rm XY}(t)=\exp[-\ii t(X_aX_b+Y_aY_b)/2].
\end{equation}
An exchange through $\pi/4$ after $X_a$ gives amplitudes in the ratio $1:-\ii$ on $10,01$. The terminal phase rotation in
\begin{equation}
 R_{z,b}(\pi/2)U_{\rm XY}(\pi/4)X_a\ket{00}
 =e^{-\ii\pi/4}\frac{\ket{10}+\ket{01}}{\sqrt2}
 \label{eq:xy}
\end{equation}
makes the result an eigenstate of $U_{\rm XY}(-\beta)$. For local cost phases $\gamma E_{10}$ and $\gamma E_{01}$ applied with a negative sign, the probability of $10$ after mixing is
\begin{equation}
 P_{10}=\tfrac12[1-\sin(2\beta)\sin(\gamma(E_{10}-E_{01}))].
\end{equation}
The two outcomes have equal probability when the cost phases coincide. Conjugation by $X_b$ gives the corresponding exchange on $00,11$.

\subsection{Three Allowed Labels}
\begin{figure}[t]
\centering
\includegraphics[width=.98\columnwidth]{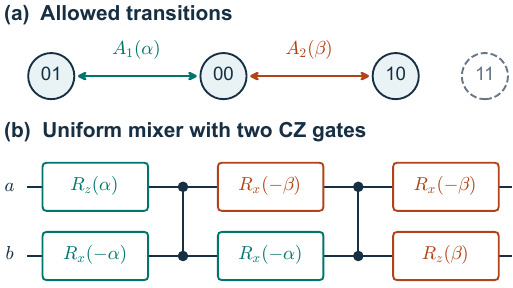}
\caption{Canonical EACT mixer. (a) Each transition couples the center to one leaf. The isolated label $11$ is forbidden. (b) The uniform mixer uses two CZ gates, shown by linked dots. Gates act from left to right. The rotations marked $\alpha$ belong to the first stage and those marked $\beta$ to the second. Each stage changes the sign of the forbidden label relative to its logical action.}
\label{fig:mixer}
\end{figure}

Use $e_0=\ket{00}$, $e_1=\ket{01}$, and $e_2=\ket{10}$ for the canonical basis, with $e_3=\ket{11}$ forbidden. Let $s=\sum_{k=0}^2s_ke_k$ be a unit vector with $s_k>0$, and put $p_k=s_k^2$. The star in Fig.~\ref{fig:mixer}(a) has two edges incident on $e_0$. For $j=1,2$, define
\begin{align}
 d_j&=\frac{s_j e_0-s_0 e_j}{\sqrt{p_0+p_j}},&
 A_j(t)&=I+(e^{-2\ii t}-1)d_jd_j^\dagger .
 \label{eq:hop}
\end{align}
Each factor rotates the phase of the component along $d_j$ and leaves the orthogonal complement unchanged. Since $d_j^\dagger s=0$, both factors fix $s$. Both also fix $e_3$. The ordered mixer is
\begin{equation}
 W(\alpha,\beta)=A_2(\beta)A_1(\alpha).
 \label{eq:ordered}
\end{equation}
Reversing the order preserves the two invariants. In general it changes the output after a cost phase, since the two projectors do not commute. Equation~\eqref{eq:ordered} defines the implemented product directly, without an approximation to evolution under their sum.

On the active two-dimensional subspace, the preferred axis is
\begin{equation}
 N_j=\frac{p_0-p_j}{p_0+p_j}Z+
       \frac{2s_0s_j}{p_0+p_j}X .
 \label{eq:axis}
\end{equation}
Its positive eigenvector is proportional to $(s_0,s_j)^T$. The first stage applies $\exp(\ii\alpha N_1)$ to $b$ when $a=0$, and the second applies $\exp(\ii\beta N_2)$ to $a$ when $b=0$. The active part of the prepared vector picks up phase $e^{\ii t}$ while the spectator retains phase one. Applying $R_z(t)$ on the control multiplies these two parts by $e^{-\ii t/2}$ and $e^{\ii t/2}$, respectively. The full stage then equals $e^{\ii t/2}A_j(t)$.

For the uniform preparation, both axes reduce to $X$. A rotation $R_{y,a}(2\arcsin(1/\sqrt3))$ followed by $R_{y,b}(\pi/2)$ controlled on $a=0$ prepares $s$. The EACT hardware circuits use this uniform state and $\alpha=\beta$. The weighted construction and independent angles describe the larger analytic family.

\subsection{Relation to Earlier Mixers}\label{sec:connection}
On the legal subspace, let $v_j=(s_0 e_0+s_j e_j)/\sqrt{p_0+p_j}$ and let $e_k$ be the idle leaf, $k\ne j$. The two tiles $\{0,j\}$ and $\{k\}$ of a staggered walk \cite{portugal} give the reflection
\begin{align}
 F_j&=2(v_jv_j^\dagger+e_ke_k^\dagger)-I=I-2d_jd_j^\dagger,\nonumber\\
 A_j(t)&=e^{-\ii t}\exp(\ii t F_j).
 \label{eq:walk}
\end{align}
The ordered legal action is therefore a staggered walk on a path. Identify the three single-excitation states of Bucher \emph{et al.} \cite{bucher} with the three binary labels. Within each matching, the exchange generator acts as $-N_j$ on the edge and as $-1$ on the idle label. One Trotter step on the path with the same edge order gives the legal product $W(t,t)$ up to a global phase after rescaling the sublayer angle.

For uniform preparation, the local Flip-or-Stay generator on a single exclusion edge \cite{flip} exchanges $0$ and $j$ and fixes both blocked labels, including $11$. Thus its phase-normalized evolution agrees with $A_j(t)$ on all four labels. The parent Hamiltonian of Wild \emph{et al.} \cite{wild} has an active block with rows $(1,-r)$ and $(-r,r^2)$, where $r=\exp(-\beta_{\rm th}w_j/2)$ for weight $w_j>0$ and inverse temperature $\beta_{\rm th}$. The physical range is $0<r\leq1$ for finite $\beta_{\rm th}\geq0$. Algebraically, setting $r=s_0/s_j$ and dividing by $1+r^2$ gives $d_jd_j^\dagger$ for any positive ratio.

The LX mixer in \cite[Fig.~4(b)]{maxk} uses two zero-controlled $X$ rotations with a common angle. Its upper wire corresponds to $b$ in Fig.~\ref{fig:mixer} and its lower wire to $a$. Here the rotations $C_1$ on $b$ and $C_2$ on $a$ have independent angles $-2\alpha$ and $-2\beta$, respectively. Each control phase commutes with its own controlled gate. For uniform preparation, the full four-dimensional product is
\begin{equation*}
 W=e^{-\ii(\alpha+\beta)/2}R_{z,b}(\beta)\,C_2 C_1\,R_{z,a}(\alpha).
\end{equation*}
The final $Z$ rotation leaves computational-basis probabilities unchanged. The initial rotation can be absorbed into a preceding diagonal layer with independently adjustable local fields. Interior rotations can similarly be included in adjacent diagonal layers. The fixed cost coefficients and common cost angle used here generally preclude that reparametrization. An echo also retains the final rotation because inverse preparation precedes measurement.

\subsection{A Phase Test for Alignment}
\begin{theorem}\label{th:align}
Keep the axes in \eqref{eq:axis} and replace the two control angles by $\theta_1,\theta_2$. Define $\delta_1=\alpha-\theta_1$, $\delta_2=\beta-\theta_2$, and denote the resulting product by $\widetilde W$. Its echo return $R=|s^\dagger\widetilde W s|^2$ satisfies
\begin{align}
 1-R=4\big[&p_0p_1\sin^2(\delta_2/2)
       +p_0p_2\sin^2(\delta_1/2)\nonumber\\
       &+p_1p_2\sin^2((\delta_1-\delta_2)/2)\big].
 \label{eq:loss}
\end{align}
For positive $p_k$, the return is one if and only if both errors vanish modulo $2\pi$.
\end{theorem}
\begin{IEEEproof}
In the first stage, the incoming ket has the positive axis eigenvector on the active pair. In the second, the outgoing bra has this property. Up to an overall phase, the first stage therefore multiplies components $0,1$ of the ket by $e^{\ii\delta_1}$, and the second multiplies components $0,2$ of the bra by $e^{\ii\delta_2}$. The overlap is
\begin{equation}
 p_0e^{\ii(\delta_1+\delta_2)}
       +p_1e^{\ii\delta_1}+p_2e^{\ii\delta_2}.
\end{equation}
Taking its squared modulus gives \eqref{eq:loss}. Positivity of the first two weights proves necessity, and substituting zero errors proves sufficiency.
\end{IEEEproof}
For uniform input and equal angles, omitting both control phases with the $X$ axes fixed gives $R=1-(8/9)\sin^2(\beta/2)$. The fixed-axis assumption is essential. With both mixing and control angles $\pi/2$, let the axes instead be $X\cos\varphi\pm Y\sin\varphi$ with $\varphi=2\pi/3$. Each stage by itself gives zero return, whereas their product returns the input up to phase (Supplementary Section S1). A product echo alone cannot identify individual errors when the axes vary.

\section{Exact Entangling Cost}
\subsection{One CZ Gate per Uniform Transition}
The conventional implementation decomposes each zero-controlled rotation with two entanglers and leaves the forbidden label fixed after removal of a global phase. Consider a different implementation of each stage. Let $D=\CZ=\operatorname{diag}(1,1,1,-1)$. For control $c$ and target $h$, define
\begin{equation}
 B_j(t)=e^{-\ii t/2}R_{z,c}(t)R_{x,h}(-t)\,D\,R_{x,h}(-t).
 \label{eq:onecz}
\end{equation}
For $c=0$ the active block is $e^{-\ii t}e^{\ii tX}$. For $c=1$ the identity $R_x(-t)ZR_x(-t)=Z$ leaves the idle leaf unchanged and reverses the sign of $11$. Hence $B_j=A_jD$. Since $D$ commutes with both factors and $D^2=I$,
\begin{equation}
 B_2(\beta)B_1(\alpha)=A_2(\beta)A_1(\alpha)
 \label{eq:cancel}
\end{equation}
on the full four-dimensional space. The two middle rotations in Fig.~\ref{fig:mixer}(b) act on different wires. Grouping the rotations by stage gives \eqref{eq:onecz} for each factor. The drawn circuit omits a global phase and equals $e^{\ii(\alpha+\beta)/2}W$. Thus separate synthesis can achieve the same two-CZ total as joint synthesis. The freedom to change intermediate phases is related to decompositions of controlled rotations up to a diagonal factor \cite{bergholm}.

\subsection{A Classification for One Forbidden Label}
An arbitrary two-qubit unitary may require three controlled-NOT gates \cite{vidal}. Let $W=(w_{ij})_{i,j=0}^2$ prescribe the action on all legal superpositions, including relative phases. The symbol $s$ below also denotes its legal restriction unless the full space is specified. With no ancilla, unitarity forces any extension to have the form $U=W\oplus\zeta$, $|\zeta|=1$, up to global phase. The input and output wire orders are fixed. Single-qubit gates are free, so a controlled-NOT and a CZ have the same cost.

The construction of Shende and Markov \cite[Prop.~10]{incomplete} implements $W\oplus1$ up to an output diagonal with two CZ gates. Two local diagonal gates cancel arbitrary output phases on $00,01,10$, leaving the phase on $11$ free. The following classification determines when this bound is tight.

\begin{theorem}\label{th:cz}
The minimum CZ count over all extensions of $W$ is
\begin{equation}
 k(W)=
 \begin{cases}
 0,& W\text{ is diagonal},\\
 1,& w_{12}=w_{21}=0,\ W\text{ is nondiagonal},\\
 2,& \text{otherwise}.
 \end{cases}
 \label{eq:cost}
\end{equation}
If exactly one of $w_{12},w_{21}$ is zero, every extension costs two CZ gates. If $q=w_{12}w_{21}\ne0$, the unique two-CZ extension has $\zeta=q/(\bar q\det W)$. Every other extension then costs three CZ gates.
\end{theorem}
\begin{IEEEproof}
Let $\Delta=\det W$, $V=(\zeta\Delta)^{-1/4}U$, and $J=Y\otimes Y$. For $V\in SU(4)$, the two-entangler criterion of Shende, Bullock, and Markov \cite[Prop.~4]{sbm} is that $\tr(VJV^T J)$ be real. Using $w_{11}w_{22}-w_{12}w_{21}=\Delta\overline{w}_{00}$ gives
\begin{equation}
 \tr(VJV^T J)=4\Rea\left(\frac{\zeta w_{00}}{\sqrt{\zeta\Delta}}\right)
      +\frac{4w_{12}w_{21}}{\sqrt{\zeta\Delta}} .
 \label{eq:trace}
\end{equation}
For $q=w_{12}w_{21}\ne0$, the last fraction is real exactly when $\zeta\Delta=q/\bar q$. All other choices require three entanglers by the criterion and the general upper bound \cite{vidal}. When $q=0$, every phase satisfies the two-entangler criterion.

For the lower bound, realign $U$ by grouping the output and input indices of the first qubit as a row and those of the second as a column. The resulting matrix is
\begin{equation}
 {\cal R}(U)=
 \begin{pmatrix}
 w_{00}&w_{01}&w_{10}&w_{11}\\
 w_{02}&0&w_{12}&0\\
 w_{20}&w_{21}&0&0\\
 w_{22}&0&0&\zeta
 \end{pmatrix}.
\end{equation}
Its rank is the operator Schmidt rank \cite{cohen}. Local factors on either side leave the rank unchanged. Product operations have rank one and a CZ has rank two. When $q\ne0$, the bottom right minor of order three is $-\zeta q\ne0$. When $w_{12}=0$ and $w_{21}\ne0$, the determinant is $\zeta w_{10}w_{02}w_{21}$. If $w_{10}=0$, row 1 would force $w_{21}=0$. If $w_{02}=0$, column 2 would have the same consequence. Thus the determinant is nonzero. Transposition covers the reverse case.

Suppose $w_{12}=w_{21}=0$. Row orthogonality gives $w_{10}\overline w_{20}=0$, isolating at least one leaf. For diagonal $W$, the product condition $w_{00}\zeta=w_{11}w_{22}$ fixes $\zeta$ uniquely. Otherwise, a choice of control wire gives a nondiagonal target block $A$ and an idle block $D=\operatorname{diag}(g,\zeta)$ with $|g|=1$. They cannot be proportional, ruling out rank one. The controlled unitary has squared operator Schmidt coefficients $2\pm|\tr(A^\dagger D)|$ (Supplementary Section S2). One CZ requires equal coefficients, hence
\[
 \tr(A^\dagger D)=g\overline{A}_{00}+\zeta\overline{A}_{11}=0.
\]
Since $|A_{00}|=|A_{11}|$, the unique solution for $A_{11}\ne0$ is $\zeta=-g\overline{A}_{00}/\overline{A}_{11}$. If $A_{11}=0$, every phase works. Conversely, a traceless $A^\dagger D$ is unitarily similar to $Z$ up to phase. Local basis changes and a control phase therefore reduce the circuit to one CZ.
\end{IEEEproof}

\begin{corollary}\label{cor:eact}
If both transitions in \eqref{eq:ordered} have nonzero transfer amplitudes, the EACT mixer costs exactly two CZ gates for every forbidden-state phase.
\end{corollary}
\begin{IEEEproof}
An input on leaf 2 cannot reach leaf 1 in this order. An input on leaf 1 reaches leaf 2 through the center with amplitude $(A_2)_{20}(A_1)_{01}\ne0$. Thus $w_{12}=0$ and $w_{21}\ne0$. Theorem~\ref{th:cz} applies.
\end{IEEEproof}

For uniform preparation, the uncompensated LX product $C_2 C_1$ in Section~\ref{sec:connection} differs from $W$ only by local $Z$ rotations and a global phase. It therefore also requires exactly two CZ gates when both transfer amplitudes are nonzero.

For comparison, the local Grover mixer on the same legal register is
\begin{equation}
 G(\phi)=I+(e^{\ii\phi}-1)ss^\dagger .
 \label{eq:grover}
\end{equation}
For $\phi\not\equiv0$ modulo $2\pi$ and positive $s_k$, the product $q=-4e^{\ii\phi}\sin^2(\phi/2)p_1p_2$ is nonzero. Since $\det G=e^{\ii\phi}$, the unique two-CZ extension assigns the phase $\zeta=e^{\ii\phi}$ to $11$. For $\zeta=1$ the minimum is three CZ gates. The processors used a six-CZ implementation of this fixed extension. Supplementary Section S2 gives a two-CZ circuit for the free extension.

The fixed-phase costs of a single stage and a local Grover mixer in Table~\ref{tab:costs} also follow from Negami's classification of rank-one phase gates \cite[Prop.~5.15]{negami}. In the two-qubit encoding, $d_j$ is a product state and $s$ is entangled. Theorem~\ref{th:cz} covers arbitrary three-label unitaries and determines when a unique forbidden phase attains the minimum.

\begin{table}[t]
\caption{CZ counts for a three-label mixer with uniform preparation. J uses joint synthesis and S uses the conventional separate rotations. Counts exclude preparation. The fixed extension has $\zeta=1$. The last column permits a free forbidden phase.}
\label{tab:costs}
\centering\small
\begin{tabular}{@{}lrrr@{}}
\toprule
Action & Measured & Fixed & Free\\
\midrule
Single stage in S & 2 & 2$^{\ast}$ & 1\\
Two stages in S & 4 & 2 & 2\\
Two stages in J & 2 & 2 & 2\\
Local Grover phase & 6 & 3 & 2\\
\bottomrule
\end{tabular}
\par\smallskip
\begin{minipage}{.97\columnwidth}\footnotesize
$^{\ast}$For an active uniform stage, the fixed minimum is one when $\cos t=0$. If $\sin t=0$, the stage is the identity and both minima are zero. The two-stage rows require nonzero transfer on both edges. Their fixed minimum constrains only the complete product. The Grover phase is nontrivial.
\end{minipage}
\end{table}
For a single stage in Table~\ref{tab:costs} with idle block $D=I$, the relative target unitary $A^\dagger D$ has eigenvalues $1$ and $e^{2\ii t}$. One CZ requires opposite eigenvalues, or $\cos t=0$ for an active stage (Supplementary Section S2). Preparing a known state has a different cost criterion.

\section{Dynamics at Equal Entangling Cost}
\subsection{Two Eigenphases on the Orthogonal Complement}
After removal of the phase on $s$, $G(\phi)$ acts as $e^{-\ii\phi}I$ on the legal plane perpendicular to $s$. The ordered product can have two distinct eigenphases on this plane. For the uniform register they are $-(\alpha+\beta)\pm\chi$, where
\begin{equation}
 \cos\chi=\cos\alpha\cos\beta+\tfrac12\sin\alpha\sin\beta .
 \label{eq:split}
\end{equation}
Indeed, the determinant on the plane is $e^{-2\ii(\alpha+\beta)}$. Expanding the trace of the two rank-one updates in \eqref{eq:hop} and using $|d_1^\dagger d_2|^2=1/4$ yields \eqref{eq:split}. The choice $\phi=\alpha+\beta$ matches the determinants after phase normalization. It leaves the splitting in \eqref{eq:split} unresolved. The following construction shows how the two mixers differ even after optimization over Grover phases.

\subsection{A Connected Example}
Consider a ring of $m\geq4$ registers. Each label $r_j\in\{0,1,2\}$ corresponds to $00,01,10$, respectively. With $r_{m+1}=r_1$, set
\begin{equation}
 C(r)=\sum_{j=1}^m\big[c(r_j)+
 \one\{r_j=1\}\one\{r_{j+1}=2\}\big],
 \quad c=(0,2,3).
 \label{eq:ring}
\end{equation}
Each term lies between zero and three. The all-zero and all-two strings attain the extrema. Starting in $s^{\otimes m}$ with uniform $s$, apply $e^{-\ii\gamma C}$ and one local mixing layer. Define $f=\EE[C]/(3m)$.

\begin{theorem}\label{th:ring}
On \eqref{eq:ring}, a common EACT setting $\gamma=\alpha=\beta=\arctan(3/4)$ in the order \eqref{eq:ordered} gives
\begin{equation}
 f_{\rm EACT}=\frac{64209656}{1318359375}\simeq 0.048704 .
\end{equation}
For every common cost angle $\gamma$ and arbitrary site phases $\phi_j$, the product of uniform-axis mixers $G(\phi_j)$ gives $f_{\rm G}>1/12$.
\end{theorem}
\begin{IEEEproof}
For any summand of \eqref{eq:ring}, the terminal mixers outside its two endpoints cancel against their adjoints. The diagonal phases involving neither endpoint also cancel. Only the two endpoints and their two outer neighbors remain. Translation invariance therefore reduces the EACT expectation to the four-site ring. At the stated angle, the base cost phase is $(4-3\ii)/5$, and the diagonal and off-diagonal entries of each active transition are $(16-12\ii)/25$ and $(9+12\ii)/25$. Summation over the 81 input and 81 output strings gives the stated rational value.

For the Grover bound, retain all cost phases and drop only the nonnegative interaction in the measured energy. Conditioning on the independent uniform neighbor labels before mixing shifts the two local leaf costs by independent Bernoulli variables $a,b$ with mean $1/3$. Put $t=e^{-\ii\gamma}$, $h=(1,t^{2+a},t^{3+b})$, $M=\sum_kh_k$, and $d_k=3h_k-M$. With phase $\phi_j$, the conditional amplitude at $k$ is
\begin{equation}
 (d_k+e^{\ii\phi_j}M)/(3\sqrt3).
\end{equation}
Averaging the squared amplitudes gives a normalized local cost $[A+\Rea(e^{\ii\phi_j}B)]/729$. Supplementary Section S3 gives the finite sums and a polynomial certificate that $4A-243>4|B|$ for $-1\leq\cos\gamma\leq1$. The expected normalized local cost thus exceeds $1/12$ at every site, independently of its mixing phase.
\end{IEEEproof}

The comparison permits an independent Grover phase at each site, as in the local construction of \cite{choi}. Each register has a budget of at most two mixer CZ gates. A trivial Grover phase can use none. The initial state and layer count are fixed. Each Grover mixer acts as $G(\phi_j)$ in \eqref{eq:grover} with a uniform axis and no additional single-qubit rotations on either side. The classical optimum is immediate. The comparison isolates a difference in one-shot mean energy. A reverse ordering occurs on a single site with costs $(0,1,1)$. Choosing $\gamma=\phi=2\pi/3$ gives unit success for $G$, whereas either EACT order has success at most $25/27$ (Supplementary Section S3). The direction of the comparison depends on the input phases.

\section{Hardware-Aware Synthesis}\label{sec:compile}
\subsection{Selecting Pairs and Freezing Coordinates}
The compiler retains calibrated nearest-neighbor edges and partitions the bipartite processor graph into disjoint matchings. For 156 variables, a designated matching supplies the candidate pairs. On the 16-wire patch, all patch edges are candidates. The scan skips edges incident on previously selected pairs. Substitution of \eqref{eq:lift} in the spin variables $z_i=1-2x_i$ maps a pivot spin to a signed product of free spins. Each original monomial contributes its absolute coefficient to an edge if both endpoints occur after parity substitution. Scoring precedes collection of like terms. In decreasing score order, the compiler considers pairs with a recognized signature and tests 24 joint assignments drawn uniformly from the labels of the tentative set of pairs. Other free bits retain their anchor values. At least 11 assignments must satisfy the original constraints for the compiler to keep the new pair. This screen estimates compatibility. It cannot certify feasibility of the product.

For each unmatched coordinate, a feasible individual flip permits a movable singleton. Its preparation is $R_y(\vartheta)$ with $\vartheta=0.50$ for anchor bit zero and $\pi-0.50$ for anchor bit one. Its axis follows the prepared bit as in warm-start mixing \cite{egger}, giving $R_y(\vartheta)R_z(-2\beta)R_y(-\vartheta)$. All other unmatched coordinates are fixed at the anchor. The ideal register thus has a known product support bound even if the cost layer entangles its movable blocks.

\subsection{The Cost Layer and Angle Fit}
After substitution of fixed bits, the compiler simplifies each remaining product on its local support. For example, on the register excluding $11$, $Z_aZ_b=Z_a+Z_b-I$. On the single-excitation register, $Z_b=-Z_a$. Discarding constants, the retained cost is
\begin{equation}
 H_2=\frac{1}{\lambda}
 \left(\sum_i h_i Z_i+\sum_{(i,j)\in\mathcal E_2}J_{ij}Z_iZ_j\right),
 \label{eq:surrogate}
\end{equation}
where $\lambda$ is the larger of one and the largest absolute retained coefficient. The set $\mathcal E_2$ contains up to 64 adjacent couplings of largest magnitude in the 156-variable experiment and up to 12 in the 16-variable experiment. Cost edges may belong to other matchings. Higher-order and nonadjacent terms enter the final score through $E$.

For a single layer, the expectation of each term of $H_2$ involves at most two endpoint blocks after cancellation of the other mixers. Each outside neighbor contributes a scalar average over its prepared labels. A neighbor coupled to both endpoints contributes one joint phase difference. Supplementary Section S4 gives the contraction. This calculation supplies exact ideal expectations of the surrogate for the angle search without processor shots. A grid of 64 points and three local searches determine the hardware angles. Templates J and S share the fit for $W(\beta,\beta)$. The processor Grover arm uses $G(\beta)\oplus1$ on each three-label block and fits its own $(\gamma,\beta)$.

\subsection{Resource Accounting}
Let $n_2,n_3$ count the two- and three-label pairs, $q=|\mathcal E_2|$, and $p$ the number of coherent layers on a fixed matching. In the selected templates, preparation uses two CZ gates per pair, exchange uses two per layer, and each cost coupling uses two per layer. For nondegenerate angles, the recorded joint and conventional separate templates, denoted by J and S, respectively, have counts
\begin{align}
 N_{\rm J}&=2(n_2+n_3)+2p(n_2+n_3+q),\nonumber\\
 N_{\rm S}&=N_{\rm J}+2pn_3 .
 \label{eq:counts}
\end{align}
Both templates avoid routing SWAPs. J uses a numerical Cartan decomposition of the joint two-stage matrix. S decomposes each controlled rotation separately with its original forbidden phase. Equation~\eqref{eq:cancel} gives an alternative to J at the same cost. The implemented Grover circuit uses inverse preparation, a phase on $00$, and forward preparation at each mixing layer. Its archived count is $N_{\rm J}+4pn_3$. Only the ideal comparison uses the matched two-CZ Grover mixer.

These counts specify the actual templates. A known two-qubit state needs at most one entangler by Schmidt decomposition \cite[Prop.~4]{incomplete}. An initial rotation sets the Schmidt coefficients, a controlled-NOT creates the two basis terms, and local gates select their bases. Replacing preparation alone would therefore remove $n_2+n_3$ gates from either EACT count. The minimum in Theorem~\ref{th:cz} applies to a mixer on arbitrary legal inputs, independently of this state-preparation choice.

\section{Processor Experiments}
\subsection{Design and Endpoints}
The experiments used IBM Fez, Kingston, and Marrakesh \cite{ibm} on December 9--10, 2026 (UTC). Table~\ref{tab:record} counts circuit executions, including repeated designs with separate shot records. Each processor contributed seven jobs. Resource counts refer to the exported native instructions before execution-service additions. Entangling depth is the longest chain of CZ gates sharing successive wires. Supplementary Section S4 describes placement and execution settings.

\begin{table}[t]
\caption{Scope of the measurements on three processors}
\label{tab:record}
\centering\small
\begin{tabular}{@{}lrrr@{}}
\toprule
Experiment & Circuits & Shots/circuit & Total shots\\
\midrule
Local forward and echo &126&2,048&258,048\\
156 variables, one round &180&4,096&737,280\\
16 variables, depth sweep &324&2,048&663,552\\
156 variables, four rounds &288&2,048&589,824\\
\midrule
Total &918&&2,248,704\\
\bottomrule
\end{tabular}
\end{table}

The decoder reads the measured free bits and reconstructs the pivots by \eqref{eq:lift}. Every decoded assignment is checked against $\Omega$. With $E_{\min}$ and $E_{\max}$ the feasible extrema of the full problem, define
\begin{equation}
 g(x)=\begin{cases}
 (E(x)-E_{\min})/(E_{\max}-E_{\min}), &x\in\Omega,\\
 1, &x\notin\Omega .
 \end{cases}
 \label{eq:score}
\end{equation}
The best gap in $K$ shots is $B_K=\min_{1\leq i\leq K}g(x_i)$. A failed batch scores one. The reported $B_{64}$ averages contiguous group minima. The full batches contain 4,096 or 2,048 shots. A measured copy of the anchor counts in all scores. The incoming anchor is an additional candidate only in the adaptive experiment and in the stated sensitivity analyses.

For a fixed compilation let $\Omega_L$ impose the fixed coordinates on $\Omega$, and let $\Omega_D\subseteq\Omega_L$ also impose the admitted pair labels. Both sets contain the anchor. Define
\begin{align}
 \ell_L&=\min_{x\in\Omega_L}g(x),\qquad
 \ell_D=\min_{x\in\Omega_D}g(x),\nonumber\\
 B_K^D&=\min\big(\{g(x_i):x_i\in\Omega_D,\ i\leq K\}\cup\{1\}\big).
 \label{eq:restricted}
\end{align}
Ubale \emph{et al.} \cite{ubale} bound the objective using the states accessible from a feasible basis state under a finite schedule of $XY$ exchanges. Here $\Omega_D$ is the intersection of the original feasible set and the support of the prepared product state after lifting. The bounds $\ell_L$ and $\ell_D$ separate the effects of fixing coordinates and restricting pair labels.

Every feasible ideal outcome belongs to $\Omega_D$. Thus ideal batches satisfy $B_K=B_K^D\geq\ell_D\geq\ell_L$. Some assignments in $\Omega_D$ may still be unreachable at the chosen angles. A hardware batch can have $B_K<\ell_D$ when it contains a globally feasible assignment that violates the local restrictions.

The original endpoint $B_K$ scores all decoded assignments. The post hoc analysis computes $B_K^D$ from the same shots, discards outcomes outside $\Omega_D$ without replacement, and assigns one if none remain. Restoring known fixed bits before lifting changes the decoded assignments. Domain filtering only restricts which assignments contribute. Supplementary Section S9 combines these rules and tests retention of the initial anchor.

For paired hardware contrasts, the statistical unit is the generator seed. The analysis first averages the three processor differences within each seed. The reported 95\% intervals are descriptive paired $t$ intervals over 12 seed means, conditional on the selected processors and execution windows. They have no multiplicity adjustment. Neither repeated shots nor the eight simultaneous local measurements supply independent hardware replications.

\subsection{Local Alignment and Forbidden Outcomes}\label{sec:echo}
Eight disjoint couplers on each processor ran the canonical three-label circuit in parallel. At each of seven angles, a forward circuit measured the population at $11$, and an echo circuit applied the inverse preparation before measuring $00$. The unaligned control used two zero-controlled $R_y(-2\beta)$ rotations without the control phases. Its ideal echo return is
\begin{equation}
 R_Y(\beta)=[(\cos(2\beta)+2\cos\beta)/3]^2 .
 \label{eq:y}
\end{equation}
The EACT and Grover circuits each have ideal return one. All three have ideal forward probability zero at $11$. For all 1,008 native two-qubit factors, the supplied code reproduced the target matrices with Frobenius error below $10^{-14}$ after alignment by a unit-modulus global phase.

\begin{figure}[t]
\centering
\includegraphics[width=.99\columnwidth]{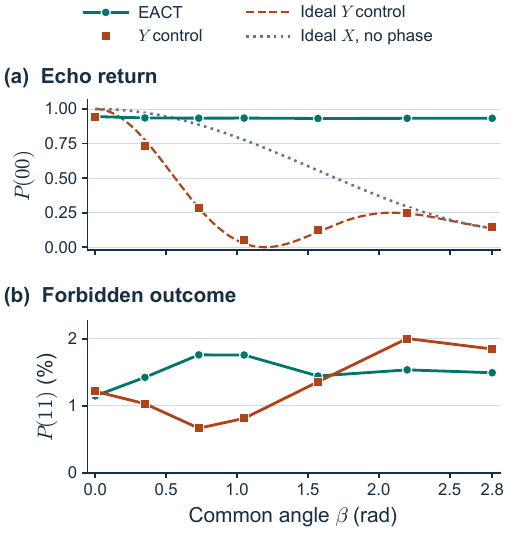}
\caption{Mean observations over 24 couplers. (a) The dashed curve predicts the measured $Y$ control. The dotted curve is the ideal prediction for the uncompensated $X$ product in \cite[Fig.~4(b)]{maxk}, with the angle convention of Section~\ref{sec:connection}. This circuit was not run on the processors. (b) Both measured designs rarely return $11$ in the forward test.}
\label{fig:echo}
\end{figure}

At zero angle both EACT and the $Y$ control used two fewer CZ gates per pair. The main comparison therefore averages the six nonzero settings in Fig.~\ref{fig:echo}. Both EACT and the $Y$ control used four CZ gates in the forward test and six in the echo. The mean return was 0.9333 for EACT and 0.2640 for the control, close to the control prediction of 0.2634. The uncompensated $X$ product in Section~\ref{sec:connection} has an ideal mean of 0.6038 over the same angles. The measured forbidden frequencies for EACT and the $Y$ control were 1.57\% and 1.29\%. The control retained local support well despite the large change in return.

The measured return distinguishes the two complete designs on the prepared state. Changing the axis along with the control phases precludes an experimental estimate of the phase contribution alone. At nonzero angles, the two forward circuits used 18 and 14 native $\sqrt X$ or $X$ instructions per pair, respectively. Preparation, inverse preparation and readout affect the echo. Its value is a state-specific return probability.

\subsection{A Single Round on 156-Variable Problems}
Twelve seeds generated three topology-dependent instances each. The retained graphs had 170, 169, and 170 edges on Fez, Kingston, and Marrakesh, respectively. Each instance included a quadratic spin objective, 101 or 102 inequalities, and 12 independent parity equations. Of 144 free coordinates, 92.69 were fixed on average.

\begin{figure}[t]
\centering
\includegraphics[width=\columnwidth]{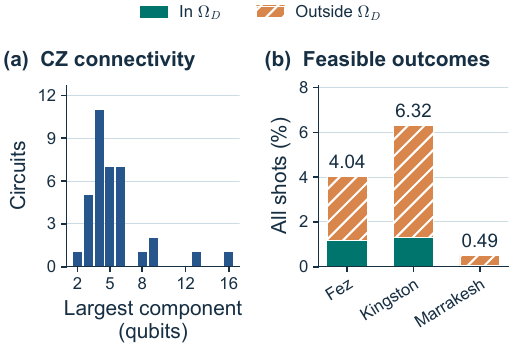}
\caption{One round of template J on 156-variable instances. (a) Maximum connected width of the native CZ graph in each circuit. (b) Feasible shots inside and outside $\Omega_D$ as percentages of all 49,152 shots per processor. The problems depend on the processor graph.}
\label{fig:domain}
\end{figure}

The processor measured 156 wires per circuit. In template J, 51--104 wires carried gates before measurement and 32.14 on average participated in a CZ. Connecting two wires whenever they shared a native CZ gave a forest in each of the 36 circuits. The largest component had a median size of five wires and a range of 2--16 (Fig.~\ref{fig:domain}). Thus the ideal state factors across small components before classical lifting, even though the original constraints can couple the resulting decisions across the full instance.

The 36 configurations contained 65 two-label pairs, 222 three-label pairs and 456 cost edges. As predicted by \eqref{eq:counts}, J used $4(65+222)+2(456)=2060$ CZ gates and S used 2,504. Joint synthesis of the same aligned mixer saved 444 CZ gates (17.73\%) over the conventional rotations in S. Mean entangling depth fell from 9.06 to 7.17. The archived Grover circuits used 2,948 CZ gates. Using optimal fixed-phase three-label mixers alone reduces this count to 2,282. Free-phase Grover and the separate construction in \eqref{eq:cancel} each give 2,060, or 1,773 with one CZ per preparation. These alternatives were not run on the processors.

\begin{table}[t]
\caption{One round on 36 processor--instance combinations. Feasibility is the percentage of decoded shots satisfying all original constraints. Lower gaps are better.}
\label{tab:single}
\centering\small
\begin{tabular}{@{}lrrrrr@{}}
\toprule
Implementation & CZ & Depth & Feas. (\%) & $B_{64}$ & $B_{4096}$\\
\midrule
EACT, J &57.22&7.17&3.62&0.6455&0.3828\\
EACT, S &69.56&9.06&3.39&0.6609&0.3932\\
J, $\gamma=0$ &57.22&7.17&3.18&0.7017&0.4437\\
Grover, archived &81.89&11.00&2.73&0.6847&0.3828\\
\bottomrule
\end{tabular}
\end{table}

Table~\ref{tab:single} covers 144 of the 180 single-round circuits. The 36 routed proxy circuits (Supplementary Section S5) used a different encoding and were excluded from the domain comparison. Template J yielded 5,335 feasible assignments in 147,456 shots and at least one in every configuration. None of the implementations in Table~\ref{tab:single} sampled a global optimum. The difference J minus S in $B_{64}$ was $-0.01545$ with paired interval $[-0.02720,-0.00370]$. Of 2,304 groups per implementation, 866 for J and 927 for S contained no feasible result. Among successful groups the respective mean minima were 0.43201 and 0.43270. The failure rates account for most of the difference in this aggregate score. The conditional means describe different subsets of groups.

At 4,096 shots J had a lower gap than S in 14 of 36 cases. The mean J minus S gap was $-0.01049$ with interval $[-0.04570,0.02473]$. S had no feasible shot on Marrakesh at seed 70005 and scored one. With the common feasible anchor retained, the mean was $+0.00214$ with interval $[-0.00823,0.01252]$. Neither analysis establishes a consistent improvement in full-batch quality.

In 144,658 of 147,456 J shots, at least one fixed free coordinate differed from its anchor value. Only 1,250 of the 5,335 feasible J shots belonged to $\Omega_D$. The best assignment lay outside $\Omega_D$ in 27 of 36 configurations. In 25 it changed a fixed bit and in four it used an excluded pair label, with two cases in both groups. Enforcing domain membership gave mean $B_{4096}^D$ of 0.42985 for J and 0.43144 for S. Restoring fixed bits instead raised feasibility for J from 3.62\% to 48.11\% and reduced $B_{4096}$ to 0.34953. For S the corresponding results were 47.46\% and 0.34827. These changes show how the treatment of the same measurement record affects the comparison.

The zero-cost control Z retained the fitted mixer at $\gamma=0$ and matched the CZ count on each edge and the entangling depth of J. Under ideal alignment it returns the prepared distribution. Since $\gamma$ scales both the local fields and the couplings in \eqref{eq:surrogate}, this comparison cannot isolate the effect of interblock coupling. Single-qubit instruction counts differed (Supplementary Section S5). For $B_{4096}$, J gave a smaller gap than Z in 33 of 36 cases. The mean difference J minus Z was $-0.06099$ with interval $[-0.09311,-0.02887]$. For $B_{4096}^D$ it was $-0.03882$ with interval $[-0.09827,0.02063]$.

Filtering changed the mean J minus Z gap by $+0.02217$ with interval $[-0.02402,0.06836]$. On Marrakesh, empty restricted batches scored one for J (seeds 70004 and 70007) and Z (70005). With the feasible anchor retained throughout, the restricted difference was $-0.05231$ with interval $[-0.06304,-0.04159]$. The estimated change reversed sign to $-0.00395$ with interval $[-0.01619,0.00829]$. Both intervals for the change included zero.

After restoration of the fixed bits, J gave a smaller gap than Z in all 36 configurations. Enforcing the allowed pair labels then changed the J minus Z difference in only four configurations. The mean paired change was $+0.000073$ with a 95\% interval of $[-0.000611,0.000758]$. These post hoc analyses use the same measurements (Supplementary Sections S6 and S9).

\subsection{Coherent Depth on 16-Variable Problems}
Twelve common problems were mapped to one 16-wire patch on each device. Each problem contained an integer equality, five or six inequalities, two parity rows, and a spin polynomial with terms through degree three. Exhaustive enumeration gave the feasible extrema. At layer $j$ of $p$, the angles were $\gamma j/p$ and $\beta(p-j+1)/p$ from the single-layer fit. The two EACT implementations again used identical angles.

\begin{figure}[t]
\centering
\includegraphics[width=\columnwidth]{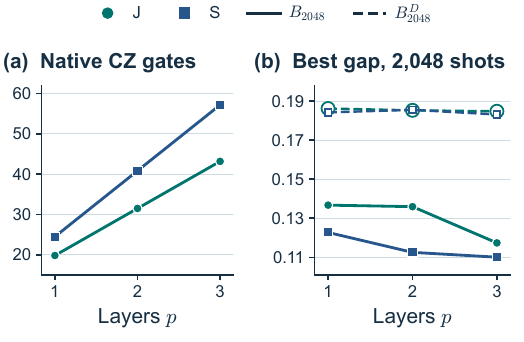}
\caption{Depth sweep on 16-variable problems. (a) Mean native CZ counts for joint synthesis (J) and conventional separate rotations (S). (b) Solid lines score all feasible outcomes. Dashed lines restrict the same batches to $\Omega_D$. The mean domain minimum is 0.18311.}
\label{fig:depth}
\end{figure}

The 36 placements contained 84 three-label pairs, saving $168p$ CZ gates for J relative to S at layer count $p$. With three layers the mean fell from 57.17 to 43.17 CZ gates (24.49\%), and mean entangling depth fell from 19.83 to 14.17. Across all 324 circuits, simulation of the native instructions on the prepared input agreed with the ideal model to within $2.7\times10^{-14}$ in vector norm after global phase alignment.

At three layers feasibility rose from 56.90\% for S to 58.74\% for J, while mean $B_{2048}$ increased from 0.11012 to 0.11743. The paired interval for the gap difference was $[-0.00840,0.02302]$. At two layers, J minus S was $+0.02338$ with interval $[0.00523,0.04153]$. Figure~\ref{fig:depth} shows why the ranking depends on the accepted outcomes.

Enumeration gave $\ell_D$ between 0.07924 and 0.26000, with mean 0.18311. For each problem all three placements yielded the same domain minimum. The 12 domains contained 20--120 feasible assignments each and excluded every global optimum. Across the three implementations and three depths, the best sample was outside $\Omega_D$ in 218 of 324 records. In 216 records its gap was strictly below $\ell_D$. Fourteen records contained a total of 17 optimal shots, all outside the corresponding domain. These were valid solutions to the original problems. The ideal circuits with the specified support restrictions could not have produced them under ordinary decoding.

Meanwhile, 313 of 324 batches also contained an assignment attaining $\ell_D$ inside the domain. At three layers $B_{2048}^D$ averaged 0.18477 for J and 0.18311 for S. The two templates tied in 34 of 36 placements. At one and two layers each comparison had 33 ties. Despite this saturation, the fractions of all shots that were feasible and in the domain at three layers were 53.77\% for J and 51.49\% for S (Supplementary Section S6). The recorded bitstrings cannot distinguish preparation, gate, and readout errors as causes of departures from that domain.

\section{Limits on Solution Quality}
\subsection{What the Initial Encoding Excludes}\label{sec:descent}
For the 36 initial 156-variable compilations, mixed-integer optimization gave mean values $\ell_L=0.26575$ and $\ell_D=0.27061$. The smallest $\ell_L$ was 0.11544. The fixed coordinates alone excluded the global optimum in every case. Restricting pair labels added 0.00486 to the mean bound. Changing the local mixer while retaining these restrictions cannot remove that component of the ideal gap.

A classical descent procedure started from the same anchor and evaluated every allowed change of one movable block. Each step accepted the best strictly improving feasible move. The search used a mean of 1,019.5 candidate checks and at most 2,280. The mean gap was 0.28646. In all 36 cases descent yielded a smaller gap than J at 4,096 shots under both ordinary decoding and fixed-bit restoration. These candidate checks use the full objective and constraints. A check and a processor shot have different costs. The comparison assesses attainable quality within the encoding. It does not compare running times.

\subsection{Changing the Matching Between Rounds}
Quantum local search can change the neighborhood explored after each round \cite{tomesh}. Here recompilation changes the allowed pairs and fixed coordinates. Both policies started from the same feasible anchor and used four rounds of template J with 2,048 shots per round. The fixed policy used matching $M_1$ in every round. The cycling policy used $M_1,M_2,M_3,M_1$. The best feasible sample replaced the anchor only if it lowered the objective. Otherwise, the anchor remained unchanged. Each policy recomputed the signatures, movable coordinates, phase Hamiltonian, and angles. These rounds use classical feedback. They differ from the coherent layers in Fig.~\ref{fig:depth}.

\begin{figure}[t]
\centering
\includegraphics[width=\columnwidth]{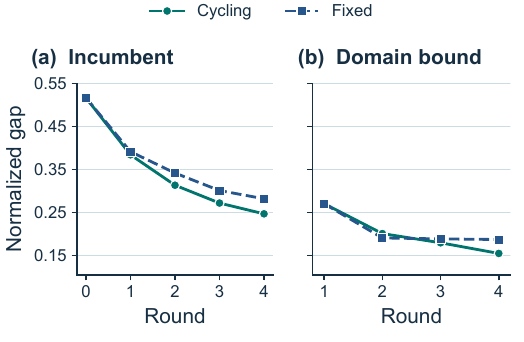}
\caption{Recompilation on 36 configurations. (a) The initial gap at round zero is common to both policies. Later points show the best feasible gap retained after each batch. (b) Each bound is evaluated at the incoming anchor for that round. The two policies can reach different anchors before their matchings differ.}
\label{fig:rounds}
\end{figure}

Starting at a mean gap of 0.51632, cycling reached 0.24697 and the fixed policy reached 0.28199 (Fig.~\ref{fig:rounds}). The mean difference, fixed minus cycling, was 0.03503 with interval $[0.01926,0.05079]$. Cycling gave a smaller gap in 30 of 36 configurations and in all 12 seed averages. The first-round circuits were logically identical but used distinct samples. Subtracting the first-round difference gave a change of 0.02777 with interval $[0.00717,0.04837]$.

Across the four rounds, cycling exposed a mean of 28.50 distinct pairs and 94.56 distinct movable coordinates. The fixed policy exposed 16.64 and 86.78, respectively. The corresponding sums of circuit CZ counts averaged 296.67 and 316.11 before multiplication by shots. The mean final-round $\ell_D$ was 0.15509 under cycling and 0.18739 under the fixed policy. Thus the observed trajectories differed both in their accessible domains and in their sampled objective values.

Hardware outcomes can violate a local restriction and still satisfy every original constraint. Of the 133 accepted improvements under cycling, 71 fell outside the ideal domain for that round. The corresponding count was 53 of 131 under fixed matching. Two cycling outcomes even fell below the computed bound for the current ideal domain. All were accepted under the original feasibility test. Summed over the recorded rounds and averaged over cases, improvements available within each incoming domain accounted for 0.21630 of the mean cumulative reduction of 0.26935 under cycling and 0.18550 of 0.23432 under fixed matching. The remaining reductions, 0.05304 and 0.04882, came from accepting better outcomes outside the corresponding domains. The decomposition conditions on the actual anchors. Rejecting those outcomes during execution could also change later circuits. The observed differences therefore do not isolate the causal effect of the matching.

A post hoc classical control repeated the block descent of Section~\ref{sec:descent} for four rounds, recompiling at its own incumbent. At a limit of 2,048 candidate checks per round, the mean final gap was 0.17548 under cycling and 0.19738 under fixed matching. Cycling thus also improved the mean outcome of a classical search. The comparison concerns solution quality. A candidate check and a processor shot have different costs (Supplementary Section S9).

\subsection{A Matched Mixer Comparison in Ideal Simulation}
The processor runs used $G(\beta)$ with six CZ gates per three-label mixer. The ideal experiment instead used the two-CZ extension, with both $G(\beta)$ and $G(2\beta)$ among the tested parameterizations. The experiment crossed 32 new seeds with the three graphs. All seven parameterizations in each configuration had the same gate budget, averaging 55.98 CZ gates and two-qubit depth 6.96. Each fit used 1,024 evaluations of the ideal surrogate. Final scoring used 256 batches of 4,096 simulated draws with common random numbers.

The tied EACT product $W(\beta,\beta)$ gave mean $B_{4096}=0.34637$, compared with 0.34252 for the determinant-matched $G(2\beta)$. Both fits optimized their own cost and mixing angles. The paired difference of 0.00385 had a 95\% interval of $[0.00280,0.00490]$. The Grover score was lower for 31 of 32 seed averages. Supplementary Section S8 gives the other angle budgets, contrasts and Holm correction \cite{holm}. This result concerns shared mixing angles and a best-of-batch statistic on random instances. Two descriptive panels with independent parameters on each three-label pair gave the reverse ordering of point estimates. The parameter counts and initialization also differed in those comparisons. Theorem~\ref{th:ring} concerns a one-shot expectation on a structured family. Neither comparison establishes a uniform ranking.

\section{Discussion and Conclusion}
In each aligned transition, the control rotation gives the spectator and the active component of the prepared state the same phase. For fixed rotation axes, the echo loss depends on both control-phase errors. The processor comparison tested this design against controlled $Y$ rotations. A phase-only experiment would keep the $X$ axes and vary the control phases independently.

With a free forbidden phase, the legal transition matrix determines the minimum entangling cost. Nonzero transfer along both EACT edges lets amplitude pass between the leaves in only one direction. This asymmetry requires two CZ gates for every extension. Uniform stages can attain this minimum separately by canceling their forbidden-label signs. A nontrivial local Grover phase also admits a two-CZ implementation, with a unique choice of the forbidden phase. The measured savings apply to the particular controlled-rotation template deployed on the same processors.

The hardware results point to two limits on interpretation. First, the largest connected component of the compiled circuit can be much smaller than the optimization problem. Second, an outcome can improve the full objective by violating a restriction introduced during compilation. The depth experiment reached the best in-domain score in most batches and still produced many better solutions outside the ideal domain. Reporting both scores distinguishes improvements in feasible sampling from changes in the assignments being searched. A matched processor comparison would fix the incoming anchor and decoding rule, synthesize both mixers with two CZ gates, and interleave their executions on the same edges.

\section*{Data and Code Availability}
The hardware job logs, processed summary tables, and verification and analysis scripts supporting the findings of this study are available from the corresponding author upon reasonable request.

\hyphenation{text represent}
\section*{Acknowledgment}
The author acknowledges the use of IBM Quantum services for this work. The views expressed are those of the author and do not reflect the official policy or position of IBM or the IBM Quantum team. ChatGPT (OpenAI) was used to assist with copy-editing, derivation checks (Sections II--IV and Supplementary Sections S1--S3), and Python scripts for circuit verification, simulation, data analysis, and plotting (Sections V--VII, Supplementary Sections S4--S9, and Figs. 1--5 and S1). The author conceived the research, reviewed and verified the resulting content, and assumes full responsibility for the manuscript.

\section*{Conflict of Interest}
The author is named as an inventor on U.S. Provisional Patent Application No.~\mbox{64/214,547} concerning the EACT circuit compilation method.

\IEEEtriggeratref{2}

\end{document}


\setlength{\abovedisplayskip}{6pt}
\setlength{\belowdisplayskip}{6pt}
{\centering\color{black}\Large\bfseries Eigenstate-Aligned Constraint-Typed Quantum Mixers\\ for Hardware-Aware Constrained Optimization\par}
{\centering\small Chia-Ho Ou \quad$\cdot$\quad Supplementary derivations and experimental methods\par}
\medskip
\hd{S1. Local dynamics and echo measurements}
\sub{Weighted states and the eigenphase splitting}
For $s=(s_0,s_1,s_2)^T$ with positive entries and $p_j=s_j^2$, the vector $d_j$ in the main text is orthogonal to $s$. In the active pair, the eigenvectors of $N_j$ are proportional to $(s_0,s_j)^T$ and $(s_j,-s_0)^T$. Their phases under the zero-controlled operation are $e^{\ii t}$ and $e^{-\ii t}$. The rotation $R_z(t)$ on the control gives the spectator and the preferred eigenvector the same phase. Removing this phase leaves $A_j(t)$. Complex phases on $s$ can be included by diagonal conjugation. Two local $Z$ rotations set both relative phases on $00,01,10$.

On the legal plane orthogonal to $s$, let $\rho=|d_1^\dagger d_2|^2=p_1p_2/[(p_0+p_1)(p_0+p_2)]$ and $u_j=e^{-2\ii t_j}-1$, with $t_1=\alpha$ and $t_2=\beta$. The trace of the product on that plane is $2+u_1+u_2+\rho u_1u_2$. Its determinant is $e^{-2\ii(\alpha+\beta)}$. The eigenvalues are $e^{-\ii(\alpha+\beta)\pm\ii\chi}$ with
\begin{equation}
 \cos\chi=\cos(\alpha-\beta)-2\rho\sin\alpha\sin\beta .
\end{equation}
Setting $\rho=1/4$ gives the uniform result. The transfer from leaf 1 to leaf 2 has magnitude
\begin{equation}
 |W_{21}|=\frac{4\sqrt{p_1p_2}\,p_0|\sin\alpha\sin\beta|}{(p_0+p_1)(p_0+p_2)}.
\end{equation}
Under the positivity assumption this expression vanishes exactly when a stage is inactive. The reverse amplitude $W_{12}$ is identically zero. Reversing the order interchanges the two directions of transfer.

\sub{Echo of the unaligned control}
Put $c=\cos\beta$ and $u=\sin\beta$. Starting from $(1,1,1)^T/\sqrt3$, the first controlled $Y$ rotation gives $(c+u,c-u,1)^T/\sqrt3$. The second gives $[c(c+u)+u,c-u,c-u(c+u)]^T/\sqrt3$. Projection onto the original state gives $(c^2-u^2+2c)/3$. Squaring yields the echo curve in the main text. This calculation keeps the same three-label support throughout.
\sub{Why the rotation axes matter}
For two successive stages, the echo return probability is the squared modulus of a single matrix element. To see what this can miss, take both stage angles and both control rotations equal to $\pi/2$. Replace the two axes by $N_+=X\cos\varphi+Y\sin\varphi$ and $N_-=X\cos\varphi-Y\sin\varphi$, respectively. After removal of the common phase, the active block of each stage equals its axis and the idle amplitude is unchanged. With $\varphi=2\pi/3$ the first stage and the complete product give, respectively,
\begin{equation}
 s\ \longmapsto\ \frac{1}{\sqrt3}(e^{-\ii\varphi},e^{\ii\varphi},1)^T
 \ \longmapsto\ \frac{1}{\sqrt3}(e^{\ii\varphi},e^{\ii\varphi},e^{-2\ii\varphi})^T
 = e^{\ii\varphi}s .
\end{equation}
Either stage applied alone has return probability $(1+2\cos\varphi)^2/9=0$, but the product has return one. Theorem 1 excludes this cancellation by fixing both axes from the amplitudes of $s$.

\sub{A phase-only comparison}
For the uniform register, omitting only the first control rotation gives $1-R=(8/9)\sin^2(\alpha/2)$. Omitting both rotations at equal stage angles gives the same functional form. A measured loss at a single common angle would consequently fail to distinguish these errors. Independent sweeps of the two control phases would provide a more specific diagnostic. The forward experiment measures the final $11$ probability. It cannot rule out transient population on that label during native synthesis. Neither phase-only sweep was carried out on the three processors.

\newpage
\hd{S2. Exact synthesis of the legal action}
\sub{The free phase in a two-qubit extension}
For $U=W\oplus\zeta$ and $J=Y\otimes Y$, direct multiplication in the basis $00,01,10,11$ gives
\begin{equation}
 \tr(UJU^T J)=2\left(\zeta w_{00}+w_{11}w_{22}+w_{12}w_{21}\right).
\end{equation}
The cofactor identity $w_{11}w_{22}-w_{12}w_{21}=(\det W)\bar w_{00}$ and division by $\sqrt{\zeta\det W}$ give the normalized trace in Theorem 2. A change of branch can reverse its sign without altering reality. The lower bound uses the rank of the realigned matrix because every product $A\otimes B$ realigns to an outer product. The minimum number of such summands is the matrix rank.

\sub{An explicit matched Grover circuit}
For uniform $s$, take $P=ss^\dagger+|11\rangle\langle11|$ in the full space and $L=R_y(-\pi/4)^{\otimes2}$. Then
\begin{equation}
 L^\dagger(2P-I)L=[2X\otimes X+Y\otimes Y-\sqrt2(Z\otimes I+I\otimes Z)]/3 .
\end{equation}
The odd and even parity blocks are $X$ and $(X-2\sqrt2 Z)/3$, respectively. Put $t=\phi/2$, $d=\arcsin(\sin(t)/3)$, $a=(t+d)/2$, $b=(t-d)/2$, and $\theta=\tfrac12\operatorname{atan2}(2\sqrt2\sin(t)/3,\cos t)$. With $V=R_z(\theta)^{\otimes2}$, the two sectors yield
\begin{equation}
 e^{\ii\phi P}=e^{\ii t}LV\exp[\ii(aX\otimes X+bY\otimes Y)]VL^\dagger.
\end{equation}
The even block uses $\cos d\,e^{-2\ii\theta}=\cos t-\ii(2\sqrt2/3)\sin t$. Conjugation by a controlled-NOT maps $X\otimes I$ and $I\otimes Z$ to $X\otimes X$ and $Z\otimes Z$. Equal local $x$ rotations through $\pi/2$ map the latter to $Y\otimes Y$. This construction needs two controlled-NOT gates, each equivalent to one CZ with target Hadamards. The forbidden label acquires phase $e^{\ii\phi}$.

\sub{Unique extension and fixed-phase cost}
Set $q=w_{12}w_{21}$, $\Delta=\det W$ and $V=(\zeta\Delta)^{-1/4}U$. When $q\ne0$, the choice $\zeta_\ast=q/(\bar q\Delta)$ is unique. In fact, the absolute imaginary part of the normalized trace is
\begin{equation}
 \left|\operatorname{Im}\tr(VJV^TJ)\right|
 =4|q|\left|\sin\left(\arg q-\tfrac12\arg(\zeta\Delta)\right)\right|
 =2|q|\,|\zeta-\zeta_\ast|.
\end{equation}
For the Grover mixer at $\zeta=1$, this quantity is $16p_1p_2|\sin(\phi/2)|^3$. For a nontrivial phase and positive weights, the fixed extension requires three CZ gates. Only the extension with $\zeta=e^{\ii\phi}$ attains the two-CZ minimum.

\sub{One active edge}
For target blocks $A$ and $D=\operatorname{diag}(g,\zeta)$, a local gate reduces the blocks to $I$ and $A^\dagger D$. The squared operator Schmidt coefficients of the controlled unitary are the eigenvalues $2\pm|\tr(A^\dagger D)|$ of the Hilbert--Schmidt Gram matrix. A CZ has equal nonzero coefficients, invariant under local factors. Hence one CZ requires zero trace. Diagonalization of a traceless relative unitary proves sufficiency. A single EACT stage has $g=1$ and trace magnitude $2|\cos t|$ when $\zeta=1$.

With $z_j=(p_0-p_j)/(p_0+p_j)$ the active block is $e^{-\ii t}(\cos t\, I+\ii\sin t\, N_j)$. For $A_{11}\ne0$, the unique zero-trace choice is
\begin{equation}
 \zeta_j=-\frac{\cos t-\ii z_j\sin t}{\cos t+\ii z_j\sin t}.
\end{equation}
If $z_j=\cos t=0$, all phases work. In the uniform case the choice $-1$ works for both stages, so their signs cancel. For unequal weights, the two single-stage extensions need only reproduce the product on the legal subspace. Their forbidden phases need not multiply to one.

\sub{Preparation cost}
A two-qubit pure state in Schmidt form is $\cos u\,|00\rangle+\sin u\,|11\rangle$ up to local basis changes. A rotation by $2u$ and a controlled-NOT suffice before the local changes. The uniform three-label state has coefficient matrix of determinant $-1/3$, so it is entangled and one CZ is necessary. This preparation argument depends on the known input and does not implement a prescribed unitary on every input.

\newpage

\hd{S3. Exact bounds for one mixing layer}
\sub{Four-site evaluation of the EACT energy}
Let $T=A_2(\beta)A_1(\alpha)$ on the legal space. For a summand on sites $j,j+1$, the two adjacent outside labels are distinct for every $m\geq4$. The cost phases involving neither endpoint cancel before the expectation is taken. This cancellation includes the edge between the outside labels when $m=4$. Uniform preparation and equal angles at each site thus give the same normalized expectation for all $m\geq4$.

For $\gamma=\alpha=\beta=\arctan(3/4)$, define $D=25^2T$. Both active two-dimensional factors, after multiplication by 25, have diagonal $16-12\ii$, off-diagonal $9+12\ii$ and spectator entry 25. Every entry of $D$ is a Gaussian integer. With $x,y\in\{0,1,2\}^4$, define
\begin{equation}
 n_y=\sum_x (4-3\ii)^{C(x)}5^{12-C(x)}
              \prod_{j=1}^4D_{y_jx_j},\qquad Z=(9\cdot5^{12}\cdot25^8)^2.
\end{equation}
Exact integer arithmetic gives $\sum_y|n_y|^2=Z$ and $\sum_y C(y)|n_y|^2/(12Z)=64209656/1318359375$.

\sub{Lower bound for every choice of ordinary Grover phases}
A right neighbor at 2 raises the cost of label 1 from 2 to 3. A left neighbor at 1 raises the cost of label 2 from 3 to 4. Write $a,b$ for the two indicators. Each combination has probability $(2-a)(2-b)/9$. For $t=e^{-\ii\gamma}$, let $h=(1,t^{2+a},t^{3+b})$, $M=\sum_k h_k$, and $d_k=3h_k-M$. Define
\begin{align}
 A&=\sum_{a,b=0}^1\sum_{k=0}^2(2-a)(2-b)c(k)(|d_k|^2+|M|^2),\\
 B&=2\sum_{a,b=0}^1\sum_{k=0}^2(2-a)(2-b)c(k)\overline{d_k}M .
\end{align}
A site's normalized contribution from $c$ is $[A+\operatorname{Re}(e^{\ii\phi_j}B)]/729$. The denominator is the product of 9 for the neighbor mixture, 27 for the squared amplitude and 3 for normalization. With $x=\cos\gamma$, the real polynomials $P=4A-243$ and $R=(P^2-16|B|^2)/9$ expand to
\begin{align}
 P(x)&=1209-632x+32x^2+576x^3+192x^4,\nonumber\\
 R(x)&=136169-212848x+262272x^2+469120x^3-686720x^4\nonumber\\
     &\hspace{1.5em}-1158144x^5+184320x^6+884736x^7+331776x^8 .
\end{align}
For a degree-$d$ polynomial $F$, expand $(1+u)^dF((l+ru)/(1+u))$ on each interval $[l,r]$. Each entry below is the smallest coefficient over all powers of $u$.
\par\begingroup\centering\small
\begin{tabular}{lrrr}\toprule
 & $[-1,0]$ & $[0,13/16]$ & $[13/16,1]$\\ \midrule
$P$ &1209& $1135875/1024$ & $1135875/1024$\\
$R$ &136169& $1555517169/1048576$ & $485379/1024$\\\bottomrule
\end{tabular}
\par\endgroup
Strict positivity for $u\geq0$ and positivity of each leading coefficient cover the closed intervals. Hence $P>4|B|$, and $(A-|B|)/729>1/12$. The interaction energy is nonnegative.

\sub{An isolated site with the reverse ranking}
For input $(1,z,z)^T/\sqrt3$ with $|z|=1$, either EACT order gives center amplitude $[d+z(1-d)]/\sqrt3$, $d=e^{-\ii(\alpha+\beta)}\cos\alpha\cos\beta$. At fixed $\alpha+\beta$, $d$ lies on a segment. The convex function $|d|+|1-d|$ attains its maximum at an endpoint, where $\alpha=\beta$ modulo $\pi$. Setting $x=\cos^2\alpha$ gives $\max_{[0,1]}[x+\sqrt{1+2x-3x^2}]=5/3$ at $x=2/3$. Thus the probability is at most $25/27$. For $z=e^{-2\pi\ii/3}$ the Grover phase $2\pi/3$ cancels both leaves. The EACT bound is attained at $\alpha=\beta=\arccos\sqrt{2/3}$ and $\gamma=\arccos(-1/3)$ with $z=e^{-\ii\gamma}$.

\newpage
\hd{S4. Compilation and experimental design}
\begingroup\fontsize{10.6pt}{12.4pt}\selectfont
\sub{Instances and anchors}
The three retained graphs for the 156-variable experiment had matching sizes $(64,62,44)$ on Fez, $(64,62,43)$ on Kingston, and $(64,62,44)$ on Marrakesh. Seeds 70000--70011 were each used on all three topologies. A planted assignment took a uniformly chosen label in $\{00,01,10\}$ on each edge of the first matching, with zero elsewhere. For each matching, the generator shuffled the edges and took the first $\lfloor0.60|M|\rfloor$. A four-case cycle assigned exclusions, inclusions or directed implications compatible with the planted bits. A global inequality with independent integer weights from 1 to 3 used the planted total plus 12.48 as its upper bound. In each of 12 disjoint groups of 13 coordinates, six randomly selected bits supplied a parity row with its planted right-hand side. Independent centered Gaussian fields and edge coefficients had standard deviations 0.75 and 1, respectively.

For the depth sweep, seeds 50000--50011 generated 12 problems shared across devices. Each objective had 16 fields, 32 pair terms and 32 cubic terms. The parity reduction used the two binary rows and the necessary parity implication of the integer equality. The two explicit rows coincide in the fourth of the four families. The resulting maps have 13 or 14 free coordinates. The separate analysis package prepared for peer review contains the original arrays and the mapping of logical variables to physical wires.

The first of 48 pivot orders sorted columns by decreasing absolute column sums over linear constraints. The others added Gaussian perturbations of standard deviation 0.35. The first generator with the smallest number of ones was retained. Up to ten starts of 60 one-bit steps minimized total violation with random flips at a local minimum. A zero-objective feasibility solve supplied the fallback. The compilation code gives the generator offsets.

\sub{Order of compatibility tests}
Each compilation initializes \texttt{numpy.random.default\_rng(12345)} once. Endpoints follow their positions in $F$, the first as the high bit. For each tentative set of pairs, the compiler draws 24 joint label assignments. Within a trial, pairs are visited in acceptance order, followed by the candidate. One uniform integer per pair indexes the admitted labels in ascending binary order. Rejected candidates consume their draws. The candidate is retained if at least 11 of the 24 lifted assignments are feasible. Reversing the nested loops changes the samples.

\sub{Single-layer expectation}
Let $S$ be the one or two blocks on which a diagonal term $O$ acts. Write $a_x$ for the prepared amplitude of the joint local label $x$ on $S$, $U_S$ for its product mixer, and $M=U_S^\dagger O U_S$. Let $H_S(x)$ contain the scaled costs entirely within $S$. For every outside neighbor $b$, let $V_b(x,r)$ include all cost terms joining $S$ to label $r$ on $b$, with prepared probability $\pi_b(r)$. Then
\begin{equation}
 \langle O\rangle=\sum_{x,y}\bar a_x a_y M_{xy} e^{\ii\gamma[H_S(x)-H_S(y)]}
 \prod_{b\in\partial S}\left(\sum_r\pi_b(r)e^{\ii\gamma[V_b(x,r)-V_b(y,r)]}\right).
\end{equation}
Tracing out the external blocks cancels their mixers and phases internal to the exterior. The product follows from independent block preparation. The weighted sum gives the surrogate expectation. The hardware searches fitted $W(\beta,\beta)$ and $G(\beta)\oplus1$ separately. J and S used the same EACT fit. Each grid used eight evenly spaced points on $[0.12,1.35]$ for $\gamma$ and $[0.15,1.25]$ for $\beta$. The best three points initialized unconstrained, nonadaptive Nelder--Mead runs of up to 60 iterations with parameter and objective tolerances $10^{-3}$ and $10^{-4}$. The minimum included the initial grid.

\sub{Placement and execution}
The compiler kept edges with reported two-qubit error below 0.05 and used 0.004 for missing estimates. For Table IV, 170 of 175 callable edges passed on Fez, 169 of 172 on Kingston and 170 of 174 on Marrakesh. The local test greedily selected disjoint edges in increasing order of $\epsilon_{ab}+0.35(\epsilon_a^{\rm ro}+\epsilon_b^{\rm ro})$. For the depth sweep, the compiler grew a patch from each candidate root by minimizing $\epsilon_{ab}+0.2\epsilon_b^{\rm ro}$ per added wire $b$. It ranked patches by maximum matching size, breaking ties by lower mean edge error. Each selected tree had 15 edges. Pair selection considered all patch edges subject to disjointness. The 156-variable policy used one designated matching per round.

Qiskit 2.6.3 used the identity layout after placement and optimization level 1. Runtime client 0.52.1 requested XY4 dynamical decoupling and gate and measurement twirling. Only CZ gates update depth, setting both wire depths to their prior maximum plus one. Each single-round submission listed J, S, archived Grover, Z and the routed proxy in that order per instance. The records neither establish execution order nor rule out drift.

\newpage
\endgroup
\hd{S5. Processor measurements and control circuits}
\sub{Echo at nonzero angles}
At $\beta=0,0.35,0.73,1.05,1.570796,2.20,2.80$ radians, eight pairs shared the 2,048 shots of each circuit. Entries give echo return and forward forbidden frequency in percent, averaged over the six nonzero angles and eight couplers per device. The unaligned $Y$ and uncompensated $X$ controls had ideal mean returns of 0.26342 and 0.60381. Only the $Y$ control was measured.
\par\begingroup\centering\small
\begin{tabular}{@{}lrrr@{}}
\toprule
Processor & EACT & Unaligned $Y$ control & Archived Grover\\ \midrule
Fez &94.56 / 1.25&26.41 / 0.97&93.40 / 1.68\\
Kingston &94.89 / 1.23&26.43 / 0.99&93.70 / 1.58\\
Marrakesh &90.54 / 2.23&26.35 / 1.91&88.63 / 2.92\\
\bottomrule
\end{tabular}
\par\endgroup
At nonzero angles, Grover used eight CZ gates per forward test and ten per echo. At $\beta=0$, both EACT and the $Y$ control used two CZ gates per forward test and four per echo. Mean returns over all seven angles were 0.9350 for EACT, 0.3611 for the $Y$ control and 0.9203 for Grover.

\sub{Decoder sensitivity on the same 156-variable measurements}
Ordinary decoding retains all measured free bits. The alternative restores known fixed bits before evaluating the affine parity map. Both rules check all original constraints. The table counts feasible shots out of 147,456 and cases with a feasible result out of 36. Both gap columns use restored bits.
\par\begingroup\centering\small
\begin{tabular}{@{}lrrrrrr@{}}
\toprule
&\multicolumn{2}{c}{Ordinary}&\multicolumn{4}{c}{Fixed bits restored}\\
\cmidrule(lr){2-3}\cmidrule(l){4-7}
Implementation&Shots&Cases&Shots&Cases&$B_{64}$&$B_{4096}$\\ \midrule
EACT, J &5,335&36&70,940&36&0.39779&0.34953\\
EACT, S &4,993&35&69,980&36&0.39705&0.34827\\
J, $\gamma=0$ &4,690&35&72,336&36&0.44657&0.39567\\
Grover, archived &4,027&36&68,257&36&0.39925&0.34959\\
\bottomrule
\end{tabular}
\par\endgroup
The $\gamma=0$ control Z retained two controlled-NOT gates per cost coupling with a barrier between them. The pair acts as the identity. Counting two-wire barriers gives mean depth 9.31. CZ depth averaged 7.17 and matched J in every case. The combined $X$ and $\sqrt X$ counts averaged 290.81 for the control and 295.00 for J. Componentwise native simulation at $\gamma=0$ recovered the prepared state up to phase with maximum vector error below $5\times10^{-14}$. After restoration, the J minus Z gap was $-0.04614$ for $B_{4096}$ with interval $[-0.05106,-0.04123]$.

\sub{Routed quadratic control}
Routing used the full callable graphs. On Fez, edge $(27,28)$ carried 3, 3, 3 and 5 CZ gates at seeds 70000, 70001, 70005 and 70008, respectively. Screening excluded this edge. The circuits in Table IV used only screened edges.

The circuit used all 156 inputs, tilted toward the anchor by $0.45$ or $\pi-0.45$, and fixed angles $\gamma=0.32$ and $\beta=0.38$. Each inequality added $1.5a_i a_j$ to objective couplings among its first 24 nonzero entries. Each parity row added 1.5 per pair in its support. The proxy kept the 320 largest absolute couplings and omitted the constraint right-hand sides, precluding an exact penalty. Tracking logical SWAPs restored measurement order before parity reconstruction. The mean counts were 399.06 SWAPs and 1,837.17 native CZ gates at mean entangling depth 487.69. No feasible shot occurred in 147,456 draws. This result is specific to the proxy, placement, routing, initialization and fixed angles.

\sub{Coherent depth}
Cells list J, S and archived Grover, in that order, over 36 placements at 2,048 shots per circuit.
\par\begingroup\centering\small
\begin{tabular}{@{}crrr@{}}
\toprule
$p$ &Mean CZ & Feasible (\%) & $B_{2048}$\\ \midrule
1&19.83 / 24.50 / 29.17&61.24 / 60.47 / 57.76&0.13675 / 0.12276 / 0.12565\\
2&31.50 / 40.83 / 50.17&59.84 / 58.71 / 55.60&0.13597 / 0.11259 / 0.10995\\
3&43.17 / 57.17 / 71.17&58.74 / 56.90 / 53.14&0.11743 / 0.11012 / 0.10945\\
\bottomrule
\end{tabular}
\par\endgroup

\newpage
\hd{S6. Sensitivity to the scoring rule}
\sub{Single-round comparisons}
Let $B$ denote $B_{4096}$ under ordinary decoding. The restricted score $B^D$ selects among the same 4,096 shots subject to all compiled restrictions, with one assigned to an empty batch. The score $B^A=\min\{B,g(L(\bar u))\}$ keeps the starting anchor as a feasible candidate for every case. Restoration sets the known fixed coordinates before lifting. Each of the 36 cases contributes one full batch per implementation. The archived Grover mixer is denoted by G and the matched zero-cost control by Z.
\par\begingroup\centering\small
\begin{tabular}{@{}lrrrrrrr@{}}
\toprule
&\multicolumn{3}{c}{Best gap}&\multicolumn{2}{c}{Feasible shots}&\multicolumn{2}{c}{Cases}\\
\cmidrule(lr){2-4}\cmidrule(lr){5-6}\cmidrule(l){7-8}
Arm & $B$ & $B^D$ & $B^A$ & All & In $\Omega_D$ & Winner outside & No shot in $\Omega_D$\\
\midrule
J &0.38275&0.42985&0.38275&5,335&1,250&27&2\\
S &0.39324&0.43144&0.38061&4,993&1,014&26&2\\
Z &0.44375&0.46867&0.43112&4,690&1,159&28&1\\
G &0.38281&0.44437&0.38281&4,027&804&26&3\\
\bottomrule
\end{tabular}
\par\endgroup
On Marrakesh, S and Z had no feasible shot at seed 70005. Omitting this configuration changes the mean J--S contrast from $-0.01049$ to $+0.00508$. The primary analysis retains all cases. Ties favor the first recorded minimum. With the anchor, J minus Z was $-0.04836$ with paired 95\% interval $[-0.06034,-0.03639]$. Under restoration the J--S difference was $+0.00126$ with interval $[-0.00218,0.00470]$.

\sub{Short batches and device variation}
If the fraction of failed groups is $f$ and the average minimum among successful groups is $m$, the unconditional mean is $f+(1-f)m$. Success is determined after decoding. Conditioning on success can change which groups enter the comparison.
\par\begingroup\centering\small
\begin{tabular}{@{}lrrrr@{}}
\toprule
Implementation & Failed groups / 2,304 & Failure (\%) & $m$ & Mean $B_{64}$\\ \midrule
J &866&37.59&0.43201&0.64550\\
S &927&40.23&0.43270&0.66095\\
Z &974&42.27&0.48325&0.70170\\
G &1,020&44.27&0.43424&0.68471\\
\bottomrule
\end{tabular}
\par\endgroup
Under J the feasible counts were 1,988 on Fez, 3,104 on Kingston and 243 on Marrakesh, each out of 49,152 shots. Of these, 578, 637 and 35 belonged to $\Omega_D$. Variation reflects both device conditions and differences between the topology-dependent problems. The experiment did not randomize a common set of 156-variable instances over devices.

\sub{Depth contrasts}
Each contrast below is J minus S, averaged first over placements for a given problem and then over the twelve problems. Intervals are pointwise paired $t$ intervals with 11 degrees of freedom. Each tie count uses the 36 placement pairs and a numerical tolerance of $10^{-9}$.
\par\begingroup\centering\small
\begin{tabular}{@{}llrrrrr@{}}
\toprule
$p$&Score& J & S & Difference & 95\% interval & Ties\\ \midrule
1 & $B_{2048}$ &0.13675&0.12276&$+0.01398$&$[-0.00720,0.03517]$&16\\
2 & $B_{2048}$ &0.13597&0.11259&$+0.02338$&$[+0.00523,0.04153]$&17\\
3 & $B_{2048}$ &0.11743&0.11012&$+0.00731$&$[-0.00840,0.02302]$&11\\
\midrule
1 & $B_{2048}^D$ &0.18617&0.18418&$+0.00199$&$[-0.00534,0.00931]$&33\\
2 & $B_{2048}^D$ &0.18525&0.18551&$-0.00026$&$[-0.00765,0.00713]$&33\\
3 & $B_{2048}^D$ &0.18477&0.18311&$+0.00165$&$[-0.00092,0.00423]$&34\\
\bottomrule
\end{tabular}
\par\endgroup
At three layers 26 J and 23 S winners lay outside $\Omega_D$. Of these, 24 and 23 beat $\ell_D$. Domain membership held for 39,646 J and 37,965 S shots out of 73,728 per arm. The paired difference was $+2.28$ percentage points $[1.46,3.10]$, positive in 30 of 36 placements and all 12 seed averages.

\newpage
\hd{S7. Domain minima and adaptive trajectories}
\sub{Feasible extrema and the effect of fixed coordinates}
The original objective uses spins $z_i=1-2x_i$. A pair term becomes $z_i z_j=1-2x_i-2x_j+4y_{ij}$, where $0\leq y_{ij}\leq x_i$, $y_{ij}\leq x_j$, and $y_{ij}\geq x_i+x_j-1$. Binary $x_i,x_j$ make the relaxation for $y_{ij}$ exact. A parity equation becomes $\sum_i H_{ri}x_i-2k_r=b_r$ with integer $k_r$. The unrestricted minimum and maximum include every original inequality. Locking a coordinate sets both bounds to the anchor value. A forbidden pair $(a,b)$ adds
\begin{equation}
 (1-2a)x_i+(1-2b)x_j\geq1-a-b .
\end{equation}
HiGHS solved all models through the SciPy mixed-integer interface with zero requested relative gap. Each solution was checked for feasibility and rescored with the spin polynomial. The largest absolute discrepancy from a stored unrestricted extremum was below $1.5\times10^{-13}$. The 36 initial cases each supplied four models. A separate round-by-round analysis recomputed 72 unrestricted extrema and 288 domain minima at the incoming anchors. No domain in these 288 records contained a global optimum.

\par\begingroup\centering\small
\begin{tabular}{@{}lrrrrrr@{}}
\toprule
&\multicolumn{2}{c}{Incumbent gap}&\multicolumn{2}{c}{Domain minimum $\ell_D$}&\multicolumn{2}{c}{Cumulative CZ}\\
\cmidrule(lr){2-3}\cmidrule(lr){4-5}\cmidrule(l){6-7}
Round & Cycling & Fixed & Cycling & Fixed & Cycling & Fixed\\ \midrule
1 &0.38407&0.39132&0.27061&0.27061&57.22&57.22\\
2 &0.31346&0.34169&0.20117&0.19106&137.17&150.94\\
3 &0.27200&0.30108&0.17979&0.18880&207.72&233.56\\
4 &0.24697&0.28199&0.15509&0.18739&296.67&316.11\\
\bottomrule
\end{tabular}
\par\endgroup
The classical control in the main text starts from the initial anchor and enumerates every alternative label on each movable block. A sweep updates the incumbent only after all candidates have been lifted, checked and scored. Search stops when no strict improvement remains or the next sweep would exceed 4,096 candidate checks. No initial case reached this cap. The control uses the full objective and constraints at every step.

\sub{Depth-dependent outcomes}
Enumeration of all 65,536 assignments gave the feasible extrema and the minimum over $\Omega_D$ for each placement. The three placements of each problem had identical logical pair lists, domain members and minima. The 12 distinct domains contained 20--120 feasible assignments each (median 65.5). Entries list J, S and archived Grover, in order. Only the final column counts shots. All other columns count circuit records.
\par\begingroup\centering\small
\begin{tabular}{@{}lrrrrr@{}}
\toprule
$p$ & Winner outside & Below $\ell_D$ & Attained $\ell_D$ within & Global hit & Optimal shots\\
\midrule
1&22 / 22 / 24 &22 / 22 / 24&34 / 35 / 35&1 / 1 / 1&1 / 1 / 2\\
2&22 / 27 / 25 &22 / 27 / 25&34 / 35 / 35&0 / 2 / 2&0 / 2 / 2\\
3&26 / 23 / 27 &24 / 23 / 27&34 / 36 / 35&1 / 2 / 4&1 / 3 / 5\\
\midrule
Total &218&216&313&14&17\\
\bottomrule
\end{tabular}
\par\endgroup
A circuit can reach its best in-domain value and still return an even better out-of-domain assignment. Thus the middle two columns can count the same batch. A domain violation is defined from the observed bitstring after decoding. It does not identify the physical origin of a change in a bit.

\sub{Attribution along the recorded adaptive paths}
Let $a$ be the incoming gap of the retained feasible assignment, $B$ the measured full-batch minimum and $B^D$ its restricted value in a round. Decompose the improvement into
\begin{equation}
 a-\min(a,B)=\big[a-\min(a,B^D)\big]+\big[\min(a,B^D)-\min(a,B)\big].
\end{equation}
Summing the first and second terms over the four rounds and then averaging over 36 cases gives 0.21630 and 0.05304 for cycling and 0.18550 and 0.04882 for fixed matching. The two paths already differed by 0.00726 in mean gap after the first-round batches. All domain tests use the incoming anchor actually recorded on each path. A hypothetical restriction at an earlier step could change the later anchors, angles and pairings.

\newpage
\hd{S8. Matched ideal experiments and reproduction}
\fontsize{10.6pt}{12.4pt}\selectfont

\sub{Ideal comparisons at a fixed circuit budget}
Seeds 81000--81031 each generated three graph variants. The table includes all seven independently refitted arms and excludes two controls that reused fitted angles. Each arm minimizes $\langle H_2\rangle$ without sample feedback, fits its own $\gamma$ and uses the singleton angle $b$ for exchange unless specified. Each configuration uses 256 batches of 4,096 shots with common uniform draws across arms.

\par\begingroup\centering\small
\begin{tabular}{@{}clcrrr@{}}
\toprule
Code & Three-label operation & Nominal angles & Feasible (\%) & $B_{64}$ & $B_{4096}$\\ \midrule
A & $W(b,b)$ &2&68.39&0.38146&0.34637\\
F & $G(2b)$ &2&68.17&0.37845&0.34252\\
B & $G(b)$ &2&67.40&0.38120&0.34456\\
C & $W(t,t)$ &3&67.91&0.38044&0.34510\\
D & $G(\phi)$ &3&68.06&0.37800&0.34225\\
E & $W(\alpha,\beta)$ &4&67.47&0.38049&0.34485\\
H & $G(\phi)$, free exchange angle &4&68.10&0.37756&0.34192\\
\bottomrule
\end{tabular}
\par\endgroup
All 96 cases were retained. The search dimension includes inactive angles in the 11 cases without two-label pairs and the two without three-label pairs. An internal plan recorded before outcome inspection specified five primary $B_{4096}$ contrasts (E--D, C--D, E--H, A--F and B--F). There was no public preregistration. Exact two-sided signed-rank tests on differences averaged over graphs within seeds gave a Holm-adjusted $p=3.46\times10^{-7}$ for A--F. Intervals for arithmetic means are unadjusted.
\sub{Shared-angle search}
For $d$ search coordinates the first 64 settings form the grid in S4, with every mixer coordinate set to the same grid value. A four-dimensional scrambled Sobol sequence of length 512 uses the problem seed minus 43000. The first $d$ coordinates of its first 192 points are scaled by $\pi$, except for the final coordinate of B, D and H, which uses $2\pi$. The best grid point and the next three lowest-energy proposals separated from all preceding starts by more than 0.075 in scaled Euclidean distance initialize local searches. The first evaluation breaks a tie.

Four nonadaptive Nelder--Mead searches each use 192 evaluations, an initial positive simplex increment of 0.035 times each scale, an iteration limit of 500 and zero stopping tolerances. Before an evaluation, $\gamma$ is clipped to $[0,\pi]$, singleton, exchange and EACT angles are reduced modulo $\pi$, and Grover phases modulo $2\pi$. In B the common angle is passed to the Grover phase before reducing the singleton angle. All 672 fits used 1,024 calls each. Six running minima per fit, at calls 64, 256, 448, 640, 832 and 1,024, permit comparison with the stored search trajectories.

\sub{Local-angle comparisons}
Two eight-arm panels included P and G, which tune each three-label pair within a single mixer family. P optimizes two EACT angles and the order per pair. G fits one ordinary Grover phase per pair. Both fit cost, singleton and exchange angles. P versus G was descriptive under the plan. Each seed covered three graphs with 128 batches per circuit. Mean $B_{4096}$ values for P and G were 0.32606 and 0.32650 for seeds 84000--84047 (144 cases) and 0.32940 and 0.33129 for seeds 85000--85031 (96 cases).

With at least one three-label pair, each fit started with 64 grid, 192 Sobol and 64 local evaluations. P initially addressed the smaller absolute effective target field first. Sweeps alternated direction. P tested both orders in 20 calls per pair. G interpolated a phase in four. After each sweep, the search refined the three common angles if evaluations remained. The search used 64 calls for this step if that left room for a full sweep and all remaining calls otherwise. In 28 G fits with eight three-label pairs, $320+8(32)+7(64)=1,024$ evaluations exhausted the budget at the end of the eighth sweep. The three cases without a three-label pair used the same four-start search for both arms. The arms differed in initialization and parameter count.

\sub{Scope of reproduction}
The offline compiler reconstructs 456 pair sets (3,669 pairs with repetitions) from problem arrays, assigned graphs and, for adaptive rounds, recorded incoming anchors. The 432 hardware angle fits include 72 initial, 288 adaptive and 72 depth fits. The programs repeat 672 shared and 480 local fits from compiled descriptors. Separate samplers reproduce the comparisons from archived angles. The processor analysis decodes the recorded shots and verifies native instruction counts. It does not rerun the devices or reconstruct unobserved noise processes.

\newpage
\hd{S9. Sensitivity to decoding and a classical search control}
\sub{Paired change in the single-round gap}
The table denotes the original $B_{4096}$ by B and the restricted $B^D_{4096}$ by D. A and DA retain the common feasible anchor in addition to the candidates in B and D, respectively. R restores the fixed coordinates before parity reconstruction. RD then also enforces the allowed pair labels. These post hoc comparisons use the same 4,096 shots per circuit. Each row gives the fitted EACT score J and the zero-cost control Z. Lower gaps are better. Each unadjusted 95\% paired $t$ interval uses the 12 seed means of the three device differences ($11$ degrees of freedom).

\par\begingroup\centering\small
\begin{tabular}{@{}llrrrrr@{}}
\toprule
Score & Candidates & J & Z & J minus Z & 95\% interval & J lower / 36\\
\midrule
B & Original constraints &0.38275&0.44375&$-0.06099$&$[-0.09311,-0.02887]$&33\\
D & Compiled domain &0.42985&0.46867&$-0.03882$&$[-0.09827,+0.02063]$&33\\
A & B with anchor &0.38275&0.43112&$-0.04836$&$[-0.06034,-0.03639]$&33\\
DA & D with anchor &0.40340&0.45571&$-0.05231$&$[-0.06304,-0.04159]$&33\\
R & Restored fixed bits &0.34953&0.39567&$-0.04614$&$[-0.05106,-0.04123]$&36\\
RD & R with pair restrictions &0.35022&0.39629&$-0.04607$&$[-0.05120,-0.04094]$&36\\
\bottomrule
\end{tabular}
\par\endgroup

For the J minus Z gap $\delta_X$ under rule $X$, the mean change $\delta_D-\delta_B$ was $+0.02217$ with interval $[-0.02402,0.06836]$. Empty batches score one. On Marrakesh, in-domain shot counts (J, Z) were $(0,1)$, $(0,2)$ and $(1,0)$ at seeds 70004, 70007 and 70005, respectively. The two empty J batches contributed $+0.02950$ to the mean change across all 36 cases. Under DA all 12 seed means favored J. With the anchor retained, the mean of $\delta_{\rm DA}-\delta_A$ was $-0.00395$ with interval $[-0.01619,0.00829]$.

After restoration, $\delta_{\rm RD}-\delta_R$ isolates the change in the contrast due to filtering pair labels on the same shots. It was positive in two configurations, negative in two and zero in 32. The mean paired change was $+0.000073$ with an unadjusted 95\% interval of $[-0.000611,0.000758]$. No equivalence margin was specified.

\par\begingroup\centering
\includegraphics[width=.97\linewidth]{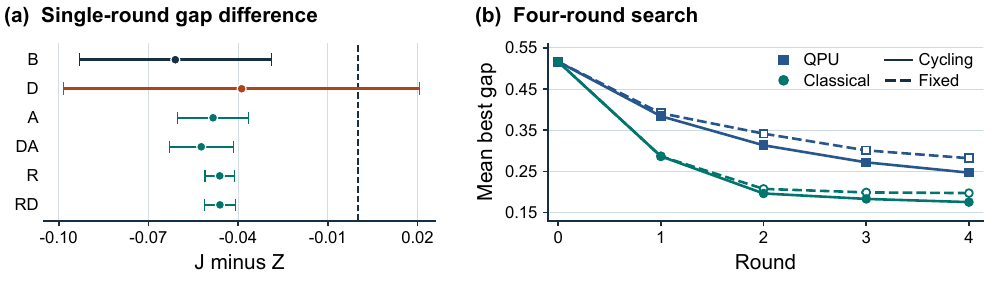}
\par\endgroup
{\small\textbf{Fig. S1.} (a) Mean J minus Z gap with pointwise 95\% paired intervals. Negative values favor J. (b) Mean incumbent gaps for 36 cases. Each curve uses its own retained solutions after round zero. The two classical policies coincide through round one. Dashed lines denote a fixed matching.\par}

\sub{Four rounds of classical block descent}
The post hoc classical control extended the descent in S7 to four rounds. The two policies started from the same feasible anchor. One cycled through $M_1,M_2,M_3,M_1$. The other used $M_1$ throughout. Each policy rebuilt its blocks around its own incumbent at the start of every round. Each sweep tested all one-block changes. Infeasible candidates counted toward the cap. The first candidate attaining the lowest feasible energy in a sweep replaced the incumbent if the reduction exceeded $10^{-10}$. A round ended if no such improvement occurred or the remaining budget could not cover a complete sweep. The count excludes block selection.

With a cap of 2,048 candidates per round, the mean total number of checks over four rounds was 1,860.08 for cycling and 1,725.50 for fixed matching. The respective mean final gaps were 0.17548 and 0.19738. Fixed minus cycling was $+0.02190$ with interval $[0.00745,0.03634]$. Cycling gave a smaller classical gap in 24 cases, fixed matching in nine, with three ties. The classical gaps were lower than the corresponding processor gaps in 34 and 35 of 36 cases, respectively. At a cap of 4,096 checks per round, the first round reproduced all single-round descent gaps and counts in S7. The final means were 0.17548 and 0.19736. These comparisons use the same objective scale. They do not match elapsed time or computational work.